\documentclass{article}
\usepackage[a4paper,margin=2.5cm]{geometry}
\usepackage[T1]{fontenc}
\usepackage{lmodern}
\usepackage{amsmath}
\usepackage{graphicx}
\usepackage{booktabs}
\usepackage{multirow}
\usepackage{subcaption}
\usepackage[table]{xcolor}
\usepackage{setspace}
\usepackage[numbers,sort&compress]{natbib}
\usepackage{authblk}
\usepackage[hidelinks]{hyperref}
\usepackage{lineno}
\usepackage{parskip}
\usepackage{hyperref}

\title{Automatic joint segmentation of the prostate and hydrogel rectal spacer on T2-weighted MRI for radiotherapy planning}
\author[1,2]{Ozkan Cigdem}
\author[3]{Silvia Zottin}
\author[4]{David L. Barbee}
\author[4]{Sravya Koduri}
\author[2]{Sherif B. Elsherif}
\author[4]{Michael J. Zelefsky}
\author[1,2]{Valentina Mazzoli}
\author[1,2]{Riccardo Lattanzi}
\affil[1]{The Bernard and Irene Schwartz Center for Biomedical Imaging, NYU Grossman School of Medicine, New York, USA}
\affil[2]{Department of Radiology, NYU Grossman School of Medicine, New York, USA}
\affil[3]{Department of Mathematics, Informatics and Physics, University of Udine, Udine, Italy}
\affil[4]{Department of Radiation Oncology, NYU Grossman School of Medicine, New York, USA}

\date{}
\begin{document}
\maketitle
\begin{abstract}
\noindent\textbf{Background and purpose:}
Hydrogel rectal spacers are increasingly used during prostate radiotherapy treatment, but they alter the appearance of the posterior prostate on magnetic resonance imaging (MRI). Available prostate segmentation models were trained on MRI without spacers. Automated delineation of both the prostate and the spacer could facilitate radiotherapy planning, spacer-placement assessment, and tracking changes on longitudinal imaging. We developed and  evaluated a deep learning model for joint segmentation of the peripheral zone (PZ) and transition zone (TZ) of the prostate, and SpaceOAR hydrogel spacer on T2-weighted (T2W) MRI.\\
\noindent\textbf{Methods:}
This retrospective study included 342 longitudinal T2W MRI scans from 57 patients with a hydrogel spacer, acquired on 1.5-T scanners. Zonal reference segmentations were generated with a PI-CAI-trained standard nnU-Net and refined by a body radiologist; spacer reference segmentations were generated with an iterative, model-assisted process. A standard 3D full-resolution nnU-Net was trained with five-fold cross-validation on 277 scans (45 patients) and evaluated on a patient-level held-out test set of 65 scans (12 patients). Performance was assessed with the Dice similarity coefficient (DSC), 95th-percentile Hausdorff distance (HD95), average symmetric surface distance (ASSD), and volumetric agreement, with patient-level bootstrap 95\% confidence intervals (CIs).\\
\noindent\textbf{Results:}
Mean DSC was 91.7\% (95\% CI, 89.6--93.4) for PZ, 94.3\% (91.0--96.5) for TZ, and 96.3\% (95.6--96.8) for the spacer; mean HD95 was 1.73, 1.85, and 1.11\,mm, and mean ASSD was 0.24, 0.30, and 0.11\,mm, respectively. Predicted and reference structure volumes agreed closely (intraclass correlation coefficients, 0.98--0.99), and within-patient volume changes across repeated scans were closely tracked (repeated-measures correlations, 0.90--0.95). A residual-encoder nnU-Net variant performed similarly. Predicted PZ volumes were slightly smaller than the reference (mean relative volume difference, $-3.0$\%).\\
\noindent\textbf{Conclusion:}
A single standard nnU-Net model achieved high internal test-set performance for joint segmentation of PZ, TZ, and SpaceOAR on T2W MRI, with mean HD95 values below 2\,mm for all structures. We are publicly releasing the trained model weights to support research in MR-guided radiotherapy.
\end{abstract}
\section{Introduction}
Prostate cancer is the second most commonly diagnosed cancer in men worldwide, with an estimated 1.47 million new cases in 2022 \citep{bray2022globolcan}. Magnetic resonance imaging (MRI) is used for local staging, radiotherapy target delineation, and follow-up monitoring, owing to its soft-tissue contrast and depiction of zonal anatomy \citep{turkbey2019pirads, salembier2018estro, panebianco2021pirr}. In radiation therapy, accurate delineation of the prostate is fundamental for treatment planning \citep{salembier2018estro}. Segmentation of the peripheral zone (PZ) and transition zone (TZ) can provide additional clinically relevant information, as these zones differ in cancer prevalence \citep{mcneal1988zonal} and are evaluated using zone-specific PI-RADS criteria \citep{turkbey2019pirads}. Zonal segmentations can also serve as anatomical priors for computer-aided lesion detection \citep{hosseinzadeh2022prior}. Accurate segmentations are critical for focal dose escalation to MRI-visible intraprostatic lesions, which was shown to improve biochemical disease-free survival without increasing toxicity in the FLAME trial \citep{kerkmeijer2021flame}. However, manual prostate and zonal contouring is time-consuming and subject to substantial inter-observer variability, particularly at the apex and base of the prostate \citep{becker2019variability, montagne2021challenge}. These limitations motivate the development of automated segmentation methods. 

Deep learning has advanced automated zonal segmentation of the prostate on T2-weighted (T2W) MRI, although the PZ remains more challenging than the TZ. A multicenter study reported external-test Dice scores of 0.87--0.89 for the central gland but 0.76 for the PZ \citep{xu2023zonal}, and a recent architecture designed specifically for the PZ reached 0.82 \citep{aziz2026swinunet}; a systematic review further noted heterogeneous datasets and methodological limitations across zonal segmentation studies \citep{wu2022review}. These studies, however, segmented only the prostate zones on MRI acquired without a rectal spacer and did not include the spacer itself, although it lies directly adjacent to the PZ.

Absorbable polyethylene glycol hydrogel spacers, such as SpaceOAR, are injected between the prostate and the rectum before radiotherapy \cite{hatiboglu2012application, karsh2018absorbable, uhl2014absorbable}. By increasing prostate--rectum separation, they reduce rectal dose and were shown in a randomized trial to lower rectal toxicity and mitigate declines in bowel quality of life \citep{mariados2015hydrogel,hamstra2017continued}. As their clinical adoption has grown \citep{miller2020meta,hall2021spaceoar}, they are increasingly present in the MRI acquired for radiotherapy planning, where they appear as hyperintense structures on T2W images directly adjacent to the posterior PZ. This limits the use of the existing segmentation models that were trained on standard prostate MRI, without rectal spacers. Segmentation of the spacer is itself clinically relevant: it enables quantitative assessment of separation and detection of asymmetric placement or rectal-wall infiltration \citep{fischervaluck2017spacer}, and facilitates transferring MRI-delineated spacer contours to CT for treatment planning \citep{miura2026spacer}.

U-Net-based convolutional networks \citep{ronneberger2015unet}, particularly the self-configuring nnU-Net framework \citep{isensee2021nnunet,isensee2024revisited}, which automatically configures the preprocessing, network architecture, and training settings based on the properties of each dataset, deliver strong MRI segmentation performance. Public prostate MRI datasets—including the Medical Segmentation Decathlon \citep{antonelli2022msd}, Prostate158 \citep{adams2022prostate158}, and PI-CAI \citep{saha2024picai}—focus on standard diagnostic MRI scans and do not include MRI used in radiotherapy with spacer annotations. Prior automated spacer segmentation studies have focused on planning CT, with reported Dice scores for non-radiopaque hydrogel ranging from 0.52, accompanied by degraded adjacent prostate and rectum contours \citep{wang2023spacer}, to 0.79 with a commercial platform \citep{miura2026spacer}. In MR-guided adaptive radiotherapy on an MR-Linac, however, the prostate and spacer are imaged with T2W MRI at each treatment fraction \citep{koduri2026spacer}, and T2W MRI clearly discriminates the spacer from surrounding structures \citep{miura2026spacer}. Automated joint segmentation of the PZ, TZ, and spacer on T2W MRI could therefore support both MRI-guided radiotherapy workflows and longitudinal monitoring after spacer placement.

In this study, we developed and evaluated an nnU-Net model for joint segmentation of the PZ, TZ, and SpaceOAR on T2W MRI in a longitudinal cohort of patients. Performance was assessed with complementary overlap-, boundary-, and volume-based metrics, scanner-specific subgroup analyses, longitudinal volume tracking, and failure analysis. The trained model weights are publicly available to enable independent replication.
\section{Materials and Methods}
\subsection{Study cohort and imaging}
This retrospective, single-institution study was approved by the Institutional Review Board of NYU Langone Health. Reporting follows the Checklist for Artificial Intelligence in Medical Imaging (CLAIM) \citep{mongan2020claim}.

The study included 342 axial T2W prostate MRI scans, each consisting of a stack of axial slices, from 57 patients with prostate cancer who received a SpaceOAR hydrogel rectal spacer and were treated on a 1.5-T MR-Linac (Unity, Elekta) between December 2023 and September 2025 \citep{koduri2026spacer}. Treatment-planning scans were acquired on a 1.5-T MR simulator (scanner A; Ingenia Ambition X, Philips), and on-treatment scans on the MR-Linac (scanner B; Unity, Elekta, with an integrated Philips Marlin 1.5-T wide-bore MRI system based on the Ingenia platform). Cohort characteristics and acquisition parameters are summarized in Table~\ref{tab:cohort}.
\subsection{Reference segmentations}
Each reference label map comprised three classes: PZ, TZ, and spacer. Zonal labels were generated semi-automatically. Preliminary PZ and TZ segmentations were produced by a standard 3D nnU-Net model trained on T2W images from the public PI-CAI dataset \citep{saha2024picai}, and were reviewed and manually corrected by an attending body radiologist using ITK-SNAP \cite{yushkevich2006user}. Spacer reference segmentations were generated with a previously described iterative, model-assisted process \citep{koduri2026spacer}. Where zonal and spacer labels overlapped, voxels were assigned to the spacer. To remove isolated annotation artifacts away from the prostate, each reference label map was restricted to a cylindrical prostate-centered region of interest extending 40\,mm beyond the gland in all directions, and label voxels outside this region were set to background. The corrected label maps were used for both model training and evaluation.
\subsection{Model development}
Data were partitioned at the patient level into a development set (45 patients; 277 scans) and a held-out test set (12 patients; 65 scans), so that all scans of a given patient belonged to a single set. Five-fold patient-level cross-validation was performed within the development set.

Both the 2D and 3D full-resolution configurations of nnU-Net v2 \citep{isensee2021nnunet} were evaluated with each T2W image as the single input channel; because the 3D model outperformed the 2D model, the standard 3D full-resolution configuration was selected. Preprocessing, patch size, network topology, and data augmentation were configured automatically by the framework, and models were trained with the default combined Dice and cross-entropy loss for 1000 epochs. For comparison, the residual-encoder variant (ResEnc-M) \citep{isensee2024revisited} of nnU-Net was trained with identical data splits. Test-set predictions were obtained by ensembling the five cross-validation models, each of which was trained on a single NVIDIA A100 GPU.
\subsection{Evaluation metrics}
Images were resampled to $0.83 \times 0.83 \times 1.0$\,mm$^3$ for training and inference, and predictions were resampled back to the original resolution, in which all metrics were computed per scan and per class \citep{maierhein2024metrics}. Overlap was quantified with the Dice similarity coefficient (DSC) and intersection over union (IoU).  Boundary agreement was quantified with the 95th percentile of the symmetric Hausdorff distance (HD95), the average symmetric surface distance (ASSD), and the surface DSC at tolerances of 1 and 3\,mm. As a surrogate for manual editing effort, the added path length (APL) was computed as the total length of the reference contour, over all axial slices, lying more than 1\,mm from the predicted contour \citep{vaassen2020apl}. Volumetric agreement was quantified with the relative volume difference, $\mathrm{RVD} = 100\,(V_\text{pred}-V_\text{ref})/V_\text{ref}$, where $V_\text{pred}$ and $V_\text{ref}$ denote the predicted and reference volumes, respectively. Surface-distance metrics were computed with the open-source \texttt{surface-distance} library \citep{nikolov2021clinically}.
\subsection{Statistical analysis}
Results are reported as mean $\pm$ standard deviation. Since each patient contributed multiple scans, 95\% confidence intervals (CIs) for the mean were estimated with a patient-level cluster bootstrap. Patients were randomly resampled with replacement 2000 times, the mean was recalculated each time from all scans of the resampled patients, and the 2.5th and 97.5th percentiles of these means formed the 95\% CI.

Agreement between predicted and reference structure volumes was assessed with the two-way, absolute-agreement, single-measure intraclass correlation coefficient, ICC(A,1) \citep{mcgraw1996icc}, and with Bland--Altman analysis, from which the bias and 95\% limits of agreement were derived \citep{bland1986statistical}.

The volume of each structure was calculated by summing the volumes of all voxels within its label. The ability of the model to track within-patient volume changes over time was assessed with the repeated-measures correlation ($r_\text{rm}$) between predicted and reference volumes \citep{bakdash2017rmcorr}. Since $r_\text{rm}$ correlates the deviations of each scan from the patient's own mean volume, it reflects agreement on within-patient change rather than on between-patient differences. Its 95\% CI was obtained with the Fisher $z$-transformation.

The two network variants were compared on paired per-scan metrics with the Wilcoxon signed-rank test, and mean paired differences are reported with cluster-bootstrap 95\% CIs. $p$ values were adjusted for multiple comparisons across all class--metric pairs with the Holm method \citep{holm1979simple}. Performance on scanner-A and scanner-B scans was compared with the Mann--Whitney $U$ test. Statistical significance was set at $p<0.05$. All analyses were performed in Python with NumPy, SciPy, and pandas.

\section{Results}
\subsection{Accuracy of the automatic segmentation}
Cohort characteristics are summarised in Table~\ref{tab:cohort}. The test set comprised 65 scans from 12 patients (12 planning scans on scanner A and 53 on-treatment scans on scanner B). The model predicted all three structures (PZ, TZ, and SpaceOAR) in every test scan.

\begin{figure}[htb!]
\centering
\includegraphics[width=\textwidth]{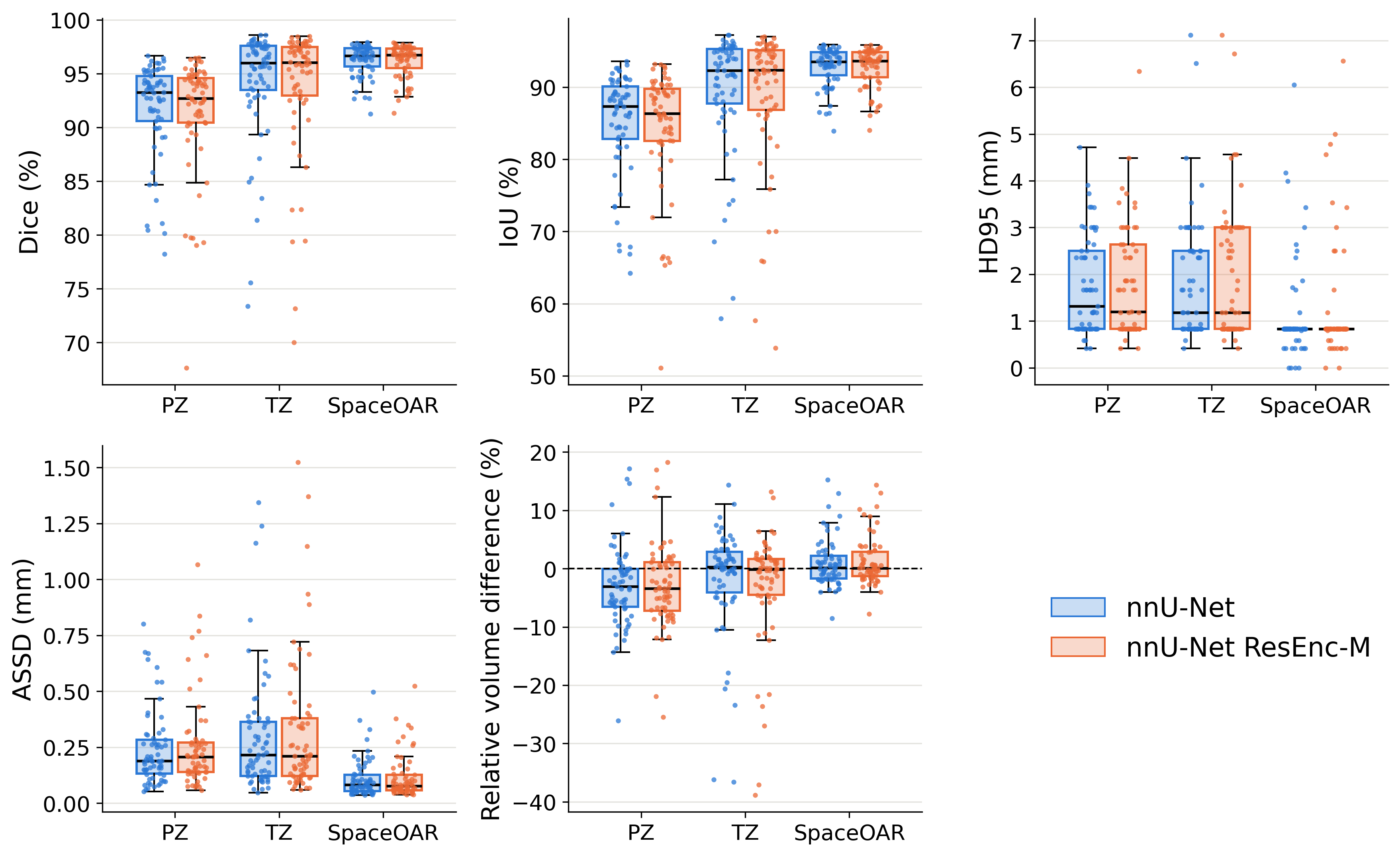}
\caption{Distribution of test-set segmentation metrics per structure for standard nnU-Net (blue) and nnU-Net ResEnc-M (orange). Each point represents one scan ($n=65$). Boxes indicate the median and interquartile range, and whiskers extend to 1.5 times the interquartile range. The dashed line in the relative volume difference panel indicates zero bias.}

\label{fig:metrics}
\end{figure}

Test-set results are given in Table~\ref{tab:main} and Figure~\ref{fig:metrics}. SpaceOAR was segmented most accurately (mean DSC: 96.3\%; 95\% CI: 95.6--96.8), followed by TZ (94.3\%; 91.0--96.5) and PZ (91.7\%; 89.6--93.4). Mean HD95 was below 2\,mm for all structures (PZ: 1.73\,mm; TZ: 1.85\,mm; SpaceOAR: 1.11\,mm). The surface DSC at 1\,mm was 93.7\%, 91.6\%, and 98.2\%, and at 3\,mm 98.8\%, 98.7\%, and 99.4\% for PZ, TZ, and SpaceOAR, respectively. The mean APL per scan was 176\,mm for PZ, 145\,mm for TZ, and 36\,mm for SpaceOAR. Predicted PZ volumes were slightly but consistently smaller than the reference (mean RVD: $-3.0\%$; 95\% CI: $-5.2$ to $-0.7$), whereas no systematic volume bias was observed for TZ ($-1.8\%$; $-7.3$ to 2.2) or SpaceOAR ($+0.9\%$; $-0.7$ to 3.1).

\begin{figure}[htb!]
\centering
\begin{subfigure}{\textwidth}
\centering
\includegraphics[width=0.95\textwidth]{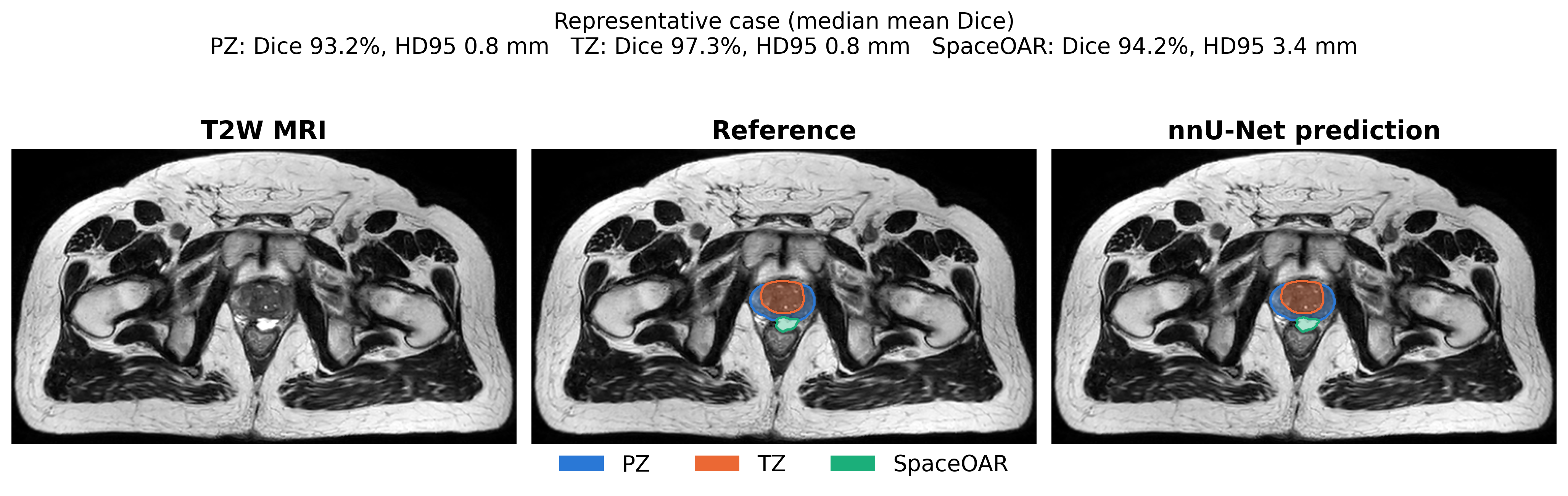}
\caption{Representative scan (mean DSC equal to the test-set median).}
\end{subfigure}
\vspace{0.4cm}
\begin{subfigure}{\textwidth}
\centering
\includegraphics[width=0.95\textwidth]{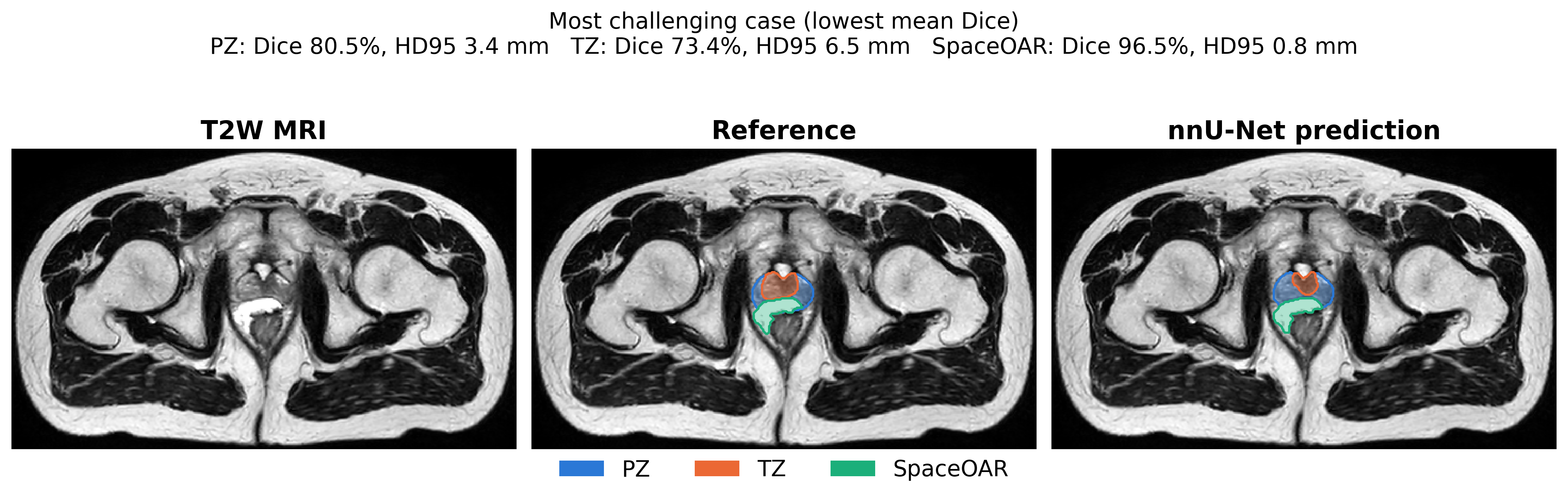}
\caption{Scan with the lowest mean DSC.}
\end{subfigure}
\caption{Axial T2W images at mid-gland level showing the full body cross-section, with reference and nnU-Net segmentations of PZ (blue), TZ (orange), and SpaceOAR (green). In (b), the TZ is under-segmented, and part of the reference TZ is predicted as PZ.}
\label{fig:examples}
\end{figure}

Representative and worst-case examples are shown in Figure~\ref{fig:examples}. Of the misclassified PZ and TZ volume, 72\% lay at the outer prostate boundary and 25\% resulted from confusion between PZ and TZ. The largest TZ errors occurred in one patient, in whom up to 26\% of the reference TZ voxels were labelled as PZ by the model; this error recurred across all scans of this patient, one of which is shown in Figure~\ref{fig:examples}b.

The ResEnc-M variant performed similarly to the standard nnU-Net (mean DSC: 91.4\%, 93.8\%, and 96.2\% for PZ, TZ, and SpaceOAR, respectively), and none of the differences between the two models was statistically significant after correction for multiple comparisons (smallest adjusted $p=0.14$; Supplementary Tables~\ref{tab:supp_resenc} and \ref{tab:supp_comparison}). Because none of the differences was statistically significant, the standard nnU-Net was selected as the final model, as it is the simpler architecture with a lower computational cost. The DSCs for PZ and TZ did not differ significantly between scanners (PZ, $p=0.099$; TZ, $p=0.716$; Supplementary Table~\ref{tab:supp_subgroup}).

\subsection{Volumetric agreement and longitudinal tracking}
\begin{figure}[htb!]
\centering
\includegraphics[width=\textwidth]{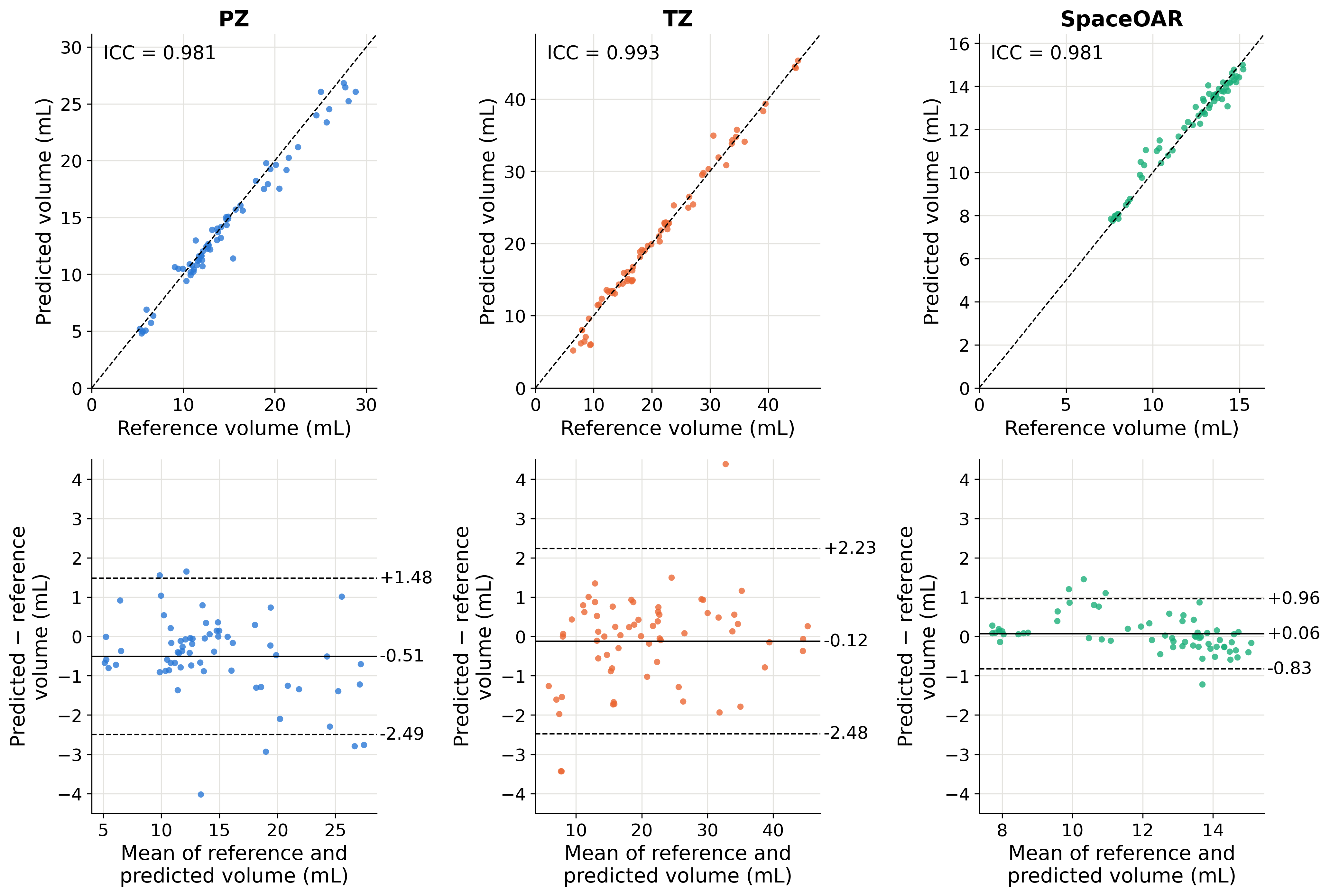}
\caption{Volumetric agreement between standard nnU-Net and the reference on the test set. Top row: predicted versus reference volume; the dashed line indicates identity. Bottom row: Bland--Altman plots; the solid line indicates the mean difference (bias), and the dashed lines indicate the 95\% limits of agreement.}
\label{fig:volume}
\end{figure}

The structure volumes calculated from the predicted and reference labels were in close agreement, with ICCs of 0.981 for PZ, 0.993 for TZ, and 0.981 for SpaceOAR (Table~\ref{tab:volume}, Figure~\ref{fig:volume}). Bland--Altman analysis showed mean biases of $-0.51$, $-0.12$, and $+0.06$\,mL, with 95\% limits of agreement of $-2.49$ to 1.48, $-2.48$ to 2.23, and $-0.83$ to 0.96\,mL for PZ, TZ, and SpaceOAR, respectively.

\begin{figure}[htb!]
\centering
\includegraphics[width=\textwidth]{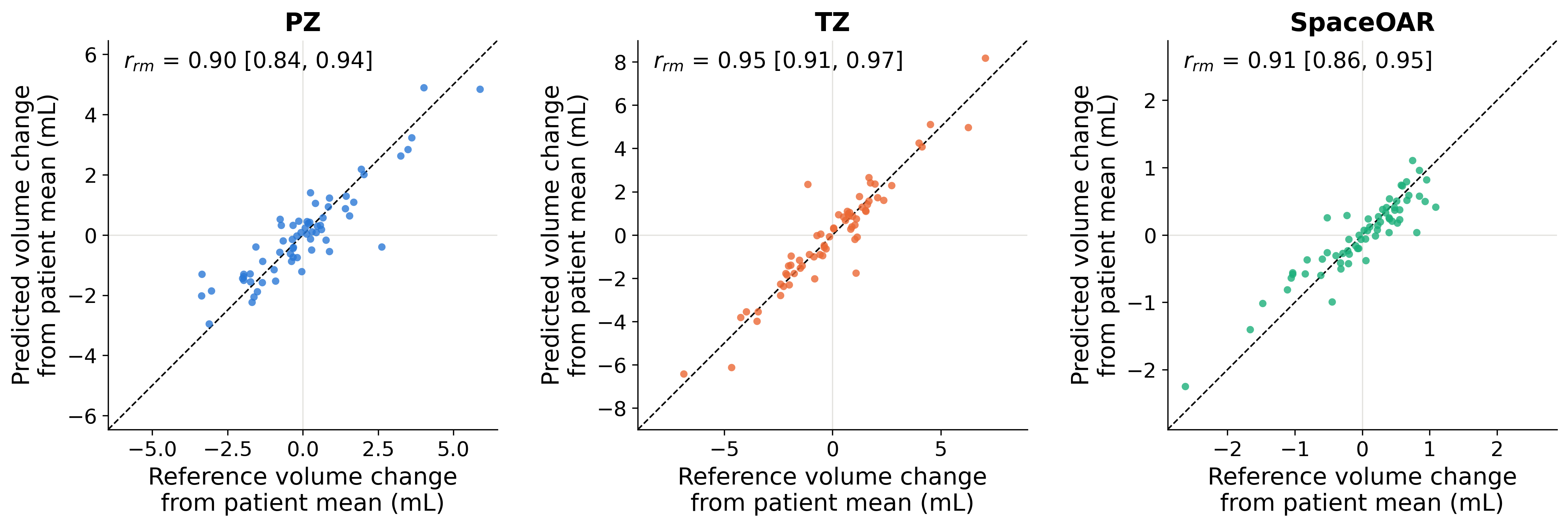}
\caption{Within-patient volume tracking on the test set (12 patients, 65 scans). Each point represents one scan, expressed as its structure volume minus the patient's mean structure volume, for the reference (horizontal axis) and the standard nnU-Net prediction (vertical axis). Points on the dashed identity line indicate exact agreement on within-patient change. The repeated-measures correlation ($r_\text{rm}$) with 95\% CI is reported on each plot.}
\label{fig:longitudinal}
\end{figure}

Within each test patient (3--7 MRI scans), changes in predicted structure volumes between scans were strongly correlated with the changes in the reference volumes. The correlation between these within-patient changes, which accounts for the multiple scans of each patient (repeated-measures correlation), was 0.90 for PZ, 0.95 for TZ, and 0.91 for SpaceOAR (Figure~\ref{fig:longitudinal}).
\begin{table}[htb!]
\centering
\caption{Cohort characteristics and T2-weighted acquisition parameters. Voxel spacing is given as in-plane $\times$ in-plane $\times$ slice thickness (mm$^3$).}
\label{tab:cohort}
\small
\renewcommand{\arraystretch}{1.15}
\begin{tabular}{@{}lcc@{}}
\toprule
\rowcolor{gray!25}
\textbf{Characteristic} & \textbf{Development set} & \textbf{Test set} \\
\midrule
Patients                              & 45        & 12       \\
MRI scans                           & 277       & 65       \\
Scans per patient, median (range)   & 6 (1--14) & 6 (3--7) \\
Scans, scanner A / scanner B        & 38 / 239  & 12 / 53  \\ 
\midrule
\addlinespace[2pt]
\rowcolor{gray!25}
\multicolumn{3}{@{}l}{Scanner A (MR simulator)} \\
\quad $0.42 \times 0.42 \times 3.0$   & 34  & 12 \\
\quad $0.45 \times 0.45 \times 3.0$   & 3   & 0  \\
\quad $0.60 \times 0.60 \times 0.7$   & 1   & 0  \\
\addlinespace[4pt]
\rowcolor{gray!25}
\multicolumn{3}{@{}l}{Scanner B (MR-Linac)} \\
\quad $0.71 \times 0.71 \times 3.0$   & 19  & 0  \\
\quad $0.74 \times 0.74 \times 3.0$   & 2   & 0  \\
\quad $0.83 \times 0.83 \times 3.0$   & 138 & 51 \\
\quad $0.83 \times 0.83 \times 2.0$   & 41  & 0  \\
\quad $0.78 \times 0.78 \times 1.2$   & 0   & 1  \\
\quad $0.69 \times 0.69 \times 1.0$   & 1   & 0  \\
\quad $0.79 \times 0.79 \times 1.0$   & 1   & 0  \\
\quad $0.80 \times 0.80 \times 1.0$   & 37  & 1  \\
\bottomrule
\end{tabular}
\end{table}
\begin{table}[htb!]
\centering
\caption{Test-set segmentation performance of standard nnU-Net (65 scans, 12 patients). Values are mean $\pm$ SD [patient-level bootstrap 95\% CI]. DSC, Dice similarity coefficient; IoU, intersection over union; HD95, 95th-percentile Hausdorff distance; ASSD, average symmetric surface distance; RVD, relative volume difference (negative values indicate under-segmentation); sDSC, surface DSC; APL, added path length per scan (1-mm tolerance).}
\label{tab:main}
\small
\renewcommand{\arraystretch}{1.25}
\resizebox{\textwidth}{!}{%
\begin{tabular}{lccc}
\toprule
\rowcolor{gray!25}
\textbf{Metric} & \textbf{PZ} & \textbf{TZ} & \textbf{SpaceOAR} \\
\midrule
DSC (\%)   & $91.74\pm4.49$ [89.64--93.40] & $94.28\pm5.17$ [90.99--96.47] & $96.26\pm1.47$ [95.58--96.77] \\
\rowcolor{gray!8}
IoU (\%)   & $85.04\pm7.25$ [81.36--87.70] & $89.57\pm8.39$ [84.27--93.23] & $92.82\pm2.67$ [91.47--93.72] \\
HD95 (mm)  & $1.73\pm1.03$ [1.36--2.17] & $1.85\pm1.33$ [1.32--2.51] & $1.11\pm1.05$ [0.75--1.66] \\
\rowcolor{gray!8}
ASSD (mm)  & $0.24\pm0.17$ [0.18--0.32] & $0.30\pm0.27$ [0.19--0.44] & $0.11\pm0.09$ [0.08--0.15] \\
RVD (\%)   & $-2.98\pm7.02$ [$-5.16$ to $-0.73$] & $-1.81\pm9.23$ [$-7.30$ to 2.21] & $0.94\pm4.09$ [$-0.74$ to 3.12] \\
\rowcolor{gray!8}
sDSC 1\,mm (\%) & $93.7\pm5.7$ [91.0--95.9] & $91.6\pm8.6$ [86.6--95.2] & $98.2\pm2.0$ [97.3--98.9] \\
sDSC 3\,mm (\%) & $98.8\pm1.8$ [98.0--99.4] & $98.7\pm3.3$ [97.1--99.7] & $99.4\pm1.2$ [98.7--99.9] \\
\rowcolor{gray!8}
APL (mm)   & $176\pm210$ [124--254] & $145\pm189$ [87--231] & $36\pm37$ [26--48] \\
\bottomrule
\end{tabular}}
\vspace{2pt}
\end{table}
\begin{table}[htb!]
\centering
\caption{Volumetric agreement between standard nnU-Net predictions and the reference on the test set. ICC, intraclass correlation coefficient (two-way, absolute agreement, single measure); LoA, limits of agreement.}
\label{tab:volume}
\small
\begin{tabular}{lcccccc}
\toprule
\rowcolor{gray!35}
& \multicolumn{2}{c}{Volume, mean $\pm$ SD (mL)} & & & \multicolumn{2}{c}{Bland--Altman (mL)} \\
\cmidrule(lr){2-3}\cmidrule(lr){6-7}
\rowcolor{gray!25}
Structure & Reference & Predicted & ICC(A,1) & Pearson $r$ & Bias & 95\% LoA \\
\midrule
PZ       & $14.78\pm6.01$  & $14.28\pm5.64$  & 0.981 & 0.987 & $-0.51$ & $-2.49$ to 1.48 \\
TZ       & $21.00\pm10.00$ & $20.88\pm10.30$ & 0.993 & 0.993 & $-0.12$ & $-2.48$ to 2.23 \\
SpaceOAR & $12.09\pm2.42$  & $12.16\pm2.23$  & 0.981 & 0.984 & $+0.06$ & $-0.83$ to 0.96 \\
\bottomrule
\end{tabular}
\vspace{2pt}
\end{table}
\section{Discussion}
We developed a standard nnU-Net model that jointly segments the PZ, TZ, and hydrogel rectal spacer on 1.5 T T2W MRI and evaluated it on a patient-level held-out test set from a longitudinal radiotherapy cohort. The model achieved mean DSCs of 91.7\%, 94.3\%, and 96.3\% for PZ, TZ, and SpaceOAR, respectively, with mean HD95 below 2\,mm for all structures, close agreement between predicted and reference volumes (ICC $\geq0.98$), and close tracking of patient volume changes across longitudinal scans ($r_\text{rm}$, 0.90--0.95).

Automated spacer segmentation on CT scans used for radiotherapy treatment planning has previously been reported, with DSCs of 0.52 \citep{wang2023spacer} and 0.79 \citep{miura2026spacer}. These results are not directly comparable with our study, because they differ in imaging modality, cohort, and reference standard. The DSC of 96.3\% that we obtained in the present study for the spacer, together with its low variability across longitudinal scans of the same patient, is associated with the excellent discrimination of the hydrogel on T2W images and supports the use of MRI for spacer delineation. Public datasets with labeled prostate zones consist predominantly of MRI scans acquired for diagnostic purposes rather than for guiding radiotherapy treatment \citep{antonelli2022msd,adams2022prostate158,saha2024picai}. Since these datasets do not include a rectal spacer, models trained on them are not exposed to the altered posterior anatomy caused by the spacer and their performance on MRI scans that include the rectal spacer has not been established. By including that type of data in the training set, our model achieved accurate segmentation of the prostate zones. The accuracy achieved is relevant to how the segmentations could be used in practice. With boundary errors of the order of 1--2\,mm and small volume biases, the automated contours could serve as a starting point for clinician review in radiotherapy contouring and provide consistent volume measurements across longitudinal scans. The labels could also be transferred to other sequences acquired within the same MRI scans and used to extract parameter values from quantitative MRI maps to monitor treatment response. For the spacer, reliable automated segmentation could support assessment of spacer placement, such as quantification of prostate--rectum separation and detection of asymmetric placement \citep{fischervaluck2017spacer}, and could facilitate the transfer of MRI-based spacer contours to the CT images used for radiotherapy planning \citep{miura2026spacer}.

The PZ volume was slightly but consistently underestimated: the predicted PZ volume was smaller than the reference volume in 49 of 65 scans, with a mean difference of $-0.51$\,mL and a mean RVD of $-3.0$\% (95\% CI, $-5.2$ to $-0.7$), whereas for TZ and the spacer the 95\% CIs of the RVD included zero. This bias should be taken into account when automated and manually delineated PZ volumes are compared or used interchangeably. Its cause was not investigated in this study. Possible approaches to reduce it include manual review of the PZ boundary when absolute PZ volumes are required, additional training data, training strategies that penalize volume or boundary errors, and correction of PZ volumes with a calibration factor derived from an independent dataset. In addition, a multi-reader reference would show whether the underestimation reflects a model error or the delineation style of the single reader.

The largest TZ errors occurred in a single patient, whose six scans had the six lowest TZ DSCs in the test set (73.4--85.3\%); excluding this patient increased the mean TZ DSC from 94.3\% to 95.7\% and decreased the mean HD95 from 1.85 to 1.59\,mm. In all scans of this patient, the predicted TZ was smaller than the reference TZ (mean RVD, $-25.7$\%): approximately half of the missed TZ volume was labeled as PZ, and the remainder as background, including the most cranial TZ slice in five of six scans. Because the error recurred in every scan of the same patient, it appears to be patient-specific rather than random; its cause could not be determined from the images.

For PZ and TZ, DSC, HD95, and ASSD did not differ significantly between scans acquired on scanner A and scanner B (all $p > 0.05$), although the in-plane voxel size of scanner B was approximately twice that of scanner A (0.83 vs 0.42\,mm). For the spacer, the differences between scanners were statistically significant but small (DSC: 95.6\% vs 96.4\%; HD95: 0.65 vs 1.21\,mm for scanner A vs B); the median spacer HD95 was equal to the in-plane voxel size on each scanner (0.42 and 0.83\,mm, respectively).

Since each patient was imaged longitudinally, the cohort allowed assessment of within-patient changes, a prerequisite for treatment-response monitoring. The strong correlations between the within-patient volume changes indicate that, when the reference volume of a structure increased or decreased between two MRI scans of the same patient, the predicted volume changed in the same direction and by a similar amount. Because these correlations were computed within each patient, they are not driven by differences in volume between patients. The scanner changed only between the planning scan (scanner A) and the on-treatment scans (scanner B); an apparent increase in spacer volume between these two scanners has previously been attributed to differences in acquisition rather than to true expansion of the hydrogel \citep{koduri2026spacer}. When only the scanner-B scans were analyzed, the correlations remained similar. Establishing the smallest volume change that the model can reliably detect will require test--retest or multi-reader data. 

The residual-encoder variant of nnU-Net, which has shown advantages on several public benchmarks \citep{isensee2024revisited}, did not outperform the standard nnU-Net configuration in this study. With a single input sequence and 277 training scans, the standard nnU-Net configuration appears sufficient, and its lower computational cost and simpler architecture favors its use in practice.

This study has limitations. The data were obtained at a single institution on two 1.5-T scanners, and the test set comprised 12 patients; generalization to other vendors, 3-T systems, and other spacer products has not been established, and external validation is required before clinical use. Because scanner A was used only for planning scans and scanner B only for on-treatment scans, scanner and treatment status were confounded, and their effects on performance cannot be separated. The reference labels for the prostate zones and for the spacer were obtained with model-assisted processes rather than by delineation from scratch, which may bias the reference towards model-like contours and favour agreement with a network of similar design. In addition, the zonal labels were refined by a single radiologist, so inter-observer variability could not be quantified and the model's performance cannot yet be placed in the context of agreement between experts. We did not compare the performance of our model against existing public prostate segmentation models on spacer-bearing MRI scans, so the extent to which such models degrade in the presence of a spacer was not quantified directly. Future work will include external validation on public zonal datasets and on spacer-bearing data from other institutions, a multi-reader study, and direct comparison with existing prostate segmentation models.
\section{Conclusion}
Our standard nnU-Net model trained on T2W MRI accurately segmented the PZ, TZ, and hydrogel rectal spacer. It accurately tracked within-patient changes in volume across longitudinal MRI scans. We have publicly released the trained model.
\section*{Data and Code Availability}
Inference instructions, evaluation code, and a link to the Zenodo repository containing the trained five-fold nnU-Net v2 model weights are available at \url{https://github.com/OzkanCigdem/prostate-spacer-seg}. The model takes an axial T2W prostate MRI image in NIfTI format as input and outputs a label map with background (0), PZ (1), TZ (2), and SpaceOAR (3). Research data are stored in an institutional repository and will be shared on request to the corresponding author.
\section*{Conflict of Interest}
There is no conflict of interest that needs to be disclosed.
\bibliographystyle{unsrtnat}
\bibliography{references}
\clearpage
\appendix
\renewcommand{\thetable}{S\arabic{table}}
\renewcommand{\thefigure}{S\arabic{figure}}
\setcounter{table}{0}
\setcounter{figure}{0}
\section*{Supplementary Material}
\begin{table}[htb!]
\centering
\caption{Test-set segmentation performance of nnU-Net ResEnc-M (65 scans, 12 patients). Values are mean $\pm$ SD [patient-level bootstrap 95\% CI].}
\label{tab:supp_resenc}
\small
\renewcommand{\arraystretch}{1.25}
\resizebox{\textwidth}{!}{%
\begin{tabular}{lccc}
\toprule
\rowcolor{gray!25}
\textbf{Metric} & \textbf{PZ} & \textbf{TZ} & \textbf{SpaceOAR} \\
\midrule
DSC (\%)   & $91.35\pm5.33$ [88.70--93.22] & $93.84\pm5.99$ [90.03--96.34] & $96.21\pm1.50$ [95.41--96.79] \\
\rowcolor{gray!8}
IoU (\%)   & $84.47\pm8.25$ [80.38--87.59] & $88.93\pm9.53$ [82.88--92.97] & $92.74\pm2.74$ [91.19--93.76] \\
HD95 (mm)  & $1.78\pm1.18$ [1.37--2.30] & $1.97\pm1.45$ [1.36--2.71] & $1.24\pm1.25$ [0.77--2.00] \\
\rowcolor{gray!8}
ASSD (mm)  & $0.26\pm0.20$ [0.19--0.36] & $0.32\pm0.31$ [0.20--0.49] & $0.12\pm0.10$ [0.08--0.17] \\
RVD (\%)   & $-2.91\pm7.33$ [$-5.07$ to $-0.68$] & $-2.86\pm9.60$ [$-8.35$ to 1.39] & $1.23\pm4.12$ [$-0.62$ to 3.59] \\
\bottomrule
\end{tabular}}
\vspace{2pt}
\end{table}
\begin{table}[htb!]
\centering
\caption{Paired comparison of nnU-Net ResEnc-M and standard nnU-Net on the test set. Values are the mean paired difference (ResEnc-M minus standard nnU-Net) [patient-level bootstrap 95\% CI] and the Holm-adjusted Wilcoxon signed-rank $p$ value.}
\label{tab:supp_comparison}
\small
\resizebox{\textwidth}{!}{%
\begin{tabular}{lcccccc}
\toprule
& \multicolumn{2}{c}{PZ} & \multicolumn{2}{c}{TZ} & \multicolumn{2}{c}{SpaceOAR} \\
\cmidrule(lr){2-3}\cmidrule(lr){4-5}\cmidrule(lr){6-7}
Metric & Difference & $p$ & Difference & $p$ & Difference & $p$ \\
\midrule
DSC (\%)  & $-0.40$ [$-1.06$, 0.01] & 0.39 & $-0.43$ [$-1.03$, $-0.05$] & 0.14 & $-0.05$ [$-0.17$, 0.06] & 1.00 \\
IoU (\%)  & $-0.57$ [$-1.47$, 0.02] & 0.39 & $-0.64$ [$-1.49$, $-0.06$] & 0.14 & $-0.08$ [$-0.30$, 0.12] & 1.00 \\
HD95 (mm) & $+0.05$ [$-0.08$, 0.22] & 1.00 & $+0.12$ [0.03, 0.19] & 0.20 & $+0.13$ [$-0.04$, 0.36] & 0.26 \\
ASSD (mm) & $+0.01$ [$-0.00$, 0.04] & 0.39 & $+0.02$ [0.00, 0.06] & 0.20 & $+0.01$ [$-0.01$, 0.02] & 1.00 \\
\bottomrule
\end{tabular}}
\end{table}
\begin{table}[htb!]
\centering
\caption{Standard nnU-Net test-set performance by scanner. Values are mean $\pm$ SD; $p$ values are from the Mann--Whitney $U$ test.}
\label{tab:supp_subgroup}
\small
\begin{tabular}{llccc}
\toprule
Structure & Metric & Scanner A ($n=12$) & Scanner B ($n=53$) & $p$ \\
\midrule
\multirow{4}{*}{PZ}       & DSC (\%)  & $93.40\pm3.59$ & $91.37\pm4.61$ & 0.099 \\
                          & IoU (\%)  & $87.80\pm5.96$ & $84.42\pm7.42$ & 0.099 \\
                          & HD95 (mm) & $1.45\pm1.15$  & $1.79\pm1.01$  & 0.197 \\
                          & ASSD (mm) & $0.22\pm0.18$  & $0.25\pm0.17$  & 0.375 \\
\midrule
\multirow{4}{*}{TZ}       & DSC (\%)  & $94.95\pm4.02$ & $94.12\pm5.42$ & 0.716 \\
                          & IoU (\%)  & $90.64\pm6.92$ & $89.33\pm8.73$ & 0.716 \\
                          & HD95 (mm) & $1.68\pm1.10$  & $1.89\pm1.39$  & 0.917 \\
                          & ASSD (mm) & $0.25\pm0.16$  & $0.31\pm0.29$  & 0.793 \\
\midrule
\multirow{4}{*}{SpaceOAR} & DSC (\%)  & $95.61\pm1.14$ & $96.40\pm1.50$ & 0.003 \\
                          & IoU (\%)  & $91.60\pm2.05$ & $93.10\pm2.74$ & 0.003 \\
                          & HD95 (mm) & $0.65\pm0.41$  & $1.21\pm1.12$  & 0.001 \\
                          & ASSD (mm) & $0.13\pm0.06$  & $0.11\pm0.09$  & 0.022 \\
\bottomrule
\end{tabular}
\end{table}
\end{document}